\documentclass[11pt,a4paper]{article}
\usepackage[margin=2.4cm]{geometry}
\usepackage[T1]{fontenc}
\usepackage{mathptmx}
\usepackage{amsmath,amssymb}
\usepackage{graphicx}
\usepackage{booktabs}
\usepackage{array}
\usepackage[font=small,labelfont=bf]{caption}
\usepackage[round,authoryear]{natbib}
\usepackage{xcolor}
\usepackage[colorlinks=true,linkcolor=blue!50!black,citecolor=blue!50!black,urlcolor=blue!50!black]{hyperref}
\usepackage{microtype}
\usepackage{placeins}

\newcommand{\tstar}{t^{*}}
\newcommand{\wmax}{w_{\max}}
\newcommand{\wout}{w_{\mathrm{out}}}

\title{Decorrelated inputs let uncoupled STDP neurons\\
divide a hidden spike pattern}
\author{Mohammad Danesh$^{2}$ and Alireza Valizadeh$^{1,2,*}$\\[4pt]
\small $^{1}$Zapata-Brice\~no Institute of Neuroscience, Madrid, Spain\\
\small $^{2}$Institute for Advanced Studies in Basic Sciences (IASBS), Zanjan, Iran\\[2pt]
\small $^{*}$Corresponding author: valizadeh@gmail.com}
\date{\small Preprint, 4 December 2026}

\begin{document}
\maketitle

\begin{abstract}
Sensory hierarchies compress: many fast input channels converge onto fewer neurons whose responses
summarise longer stretches of time. We study the first step of this compression for spike patterns. A
population of leaky integrate-and-fire neurons with spike-timing-dependent plasticity (STDP) reads a
spike pattern hidden in Poisson activity. Uncoupled neurons that read the same afferents with random
weights receive input correlated at 0.74 and learn copies of one another: 200 neurons settle on about five
effective positions and leave 43\% of the pattern unread. The usual remedy is lateral inhibition between
the neurons. We show that decorrelating their inputs is enough. If each neuron reads a random half of the
afferents and each contact has a fixed random delay of up to 10~ms, the input correlation falls to 0.29,
in agreement with a closed-form expression, copies disappear, and 200 neurons spread over $38\pm6$
effective positions that cover $94\pm3\%$ of the pattern, with no false alarms. Across a sweep of the
shared fraction of afferents and the range of delays, the outcome follows the correlation of the input
driven by the pattern itself more closely than the correlation of the background. The three-phase STDP
window derived for a single neuron is needed: with a plain exponential window the decorrelated neurons
stop copying each other but drift to the onset of the pattern and fire in bursts, while with the
three-phase window the division holds over an hour of learning. Lateral inhibition on shared inputs
separates the neurons in time but cannot stop neurons that fire on the same input spike from copying each
other; fast inhibition added to decorrelated inputs raises the number of positions further, so the two
mechanisms are complementary. The population turns 2000 noisy channels into a sparse sequence of events,
each integrating about 5~ms of input, with a receptive field of about 10~ms in pattern time when delays
are present, and timed to a millisecond.
\end{abstract}

\section{Introduction}

Sensory systems compress what they receive. Along the visual pathway, neurons in higher areas pool the
outputs of many neurons with small spatial receptive fields and respond to larger regions of space. The
same holds in time. Cortical areas form a hierarchy of temporal receptive windows: early sensory areas
respond reliably to their input whatever its temporal structure on long scales, while higher areas need
information accumulated over seconds to minutes \citep{Hasson2008,Lerner2011}. Intrinsic timescales
of single neurons increase along the same hierarchy \citep{Murray2014}. Each stage thus trades fine
temporal detail for a compact description of a longer stretch of time.

How such a stage could be learned from spike timing alone is not known. A natural first step is the
detector of a repeating spike pattern. A single leaky integrate-and-fire neuron with STDP becomes
selective to a spike pattern that repeats at random times in equally dense Poisson activity
\citep{Masquelier2008}. In the preceding paper we gave a closed-form account of what such a neuron
learns \citep{Paper1}. It learns the coincidence of the roughly $\lambda\tstar$ pattern spikes that
arrive in a window of length
\begin{equation}
\tstar = \tau_m \ln\frac{\rho}{\rho-1}, \qquad \rho = \frac{\lambda\tau_m}{k},
\label{eq:tstar}
\end{equation}
where $\lambda$ is the input density, $\tau_m$ the membrane time constant and $k=\theta/\wmax$ the number
of maximal inputs needed to reach threshold. Its output spike is a single, reproducible event that stands
for the content of that window. Seen from the next stage, the neuron has replaced about a dozen input
spikes, scattered over several milliseconds among hundreds of distractor spikes, by one spike. This is a
compression: many channels become one, the background is discarded, and the order of the spikes inside
the window no longer matters. What is lost is the fine structure within the window. What is gained is a
label for the window that downstream neurons can read.

A population of such neurons could compress a whole pattern, but only if its members read different
windows. They do not do so on their own. Neurons that receive the same afferents with independent random
weights receive strongly correlated input. They prefer the same moments of the pattern, and STDP then
locks all of them to the same coincidences \citep{Masquelier2009}. The established remedy acts on the
outputs. A one-winner-take-all lateral inhibition lets the first neuron to fire silence the others, so the
neurons stack along the pattern and each learns a different part of it \citep{Masquelier2009}. This
remedy has costs. It needs wiring between the readout neurons and strong, fast inhibition. Learning
becomes serial, because each neuron's position depends on the neurons that fire before it. The result is
non-redundant: one neuron per position, so losing a neuron loses a part of the pattern. Lateral
inhibition of this kind is also the standard way to make STDP networks learn different features
\citep{Nessler2013,DiehlCook2015,Kheradpisheh2018}. In the pattern-detection setting it does a second
job as well. Under the classical STDP window a neuron's latency drifts to the onset of the pattern, because
STDP favours the earliest inputs \citep{Song2000,Guyonneau2005,Masquelier2008}, and in
\citet{Masquelier2009} it is the inhibition that keeps the later neurons away from the onset. The preceding
paper showed that a three-phase window, whose potentiation turns into depression for inputs that lead the
spike by more than a few milliseconds \citep{Nishiyama2000,WittenbergWang2006,Waddington2012}, stops this
drift in a single neuron \citep{Paper1}.

\begin{figure}[tbp]
\centering
\includegraphics[width=\linewidth]{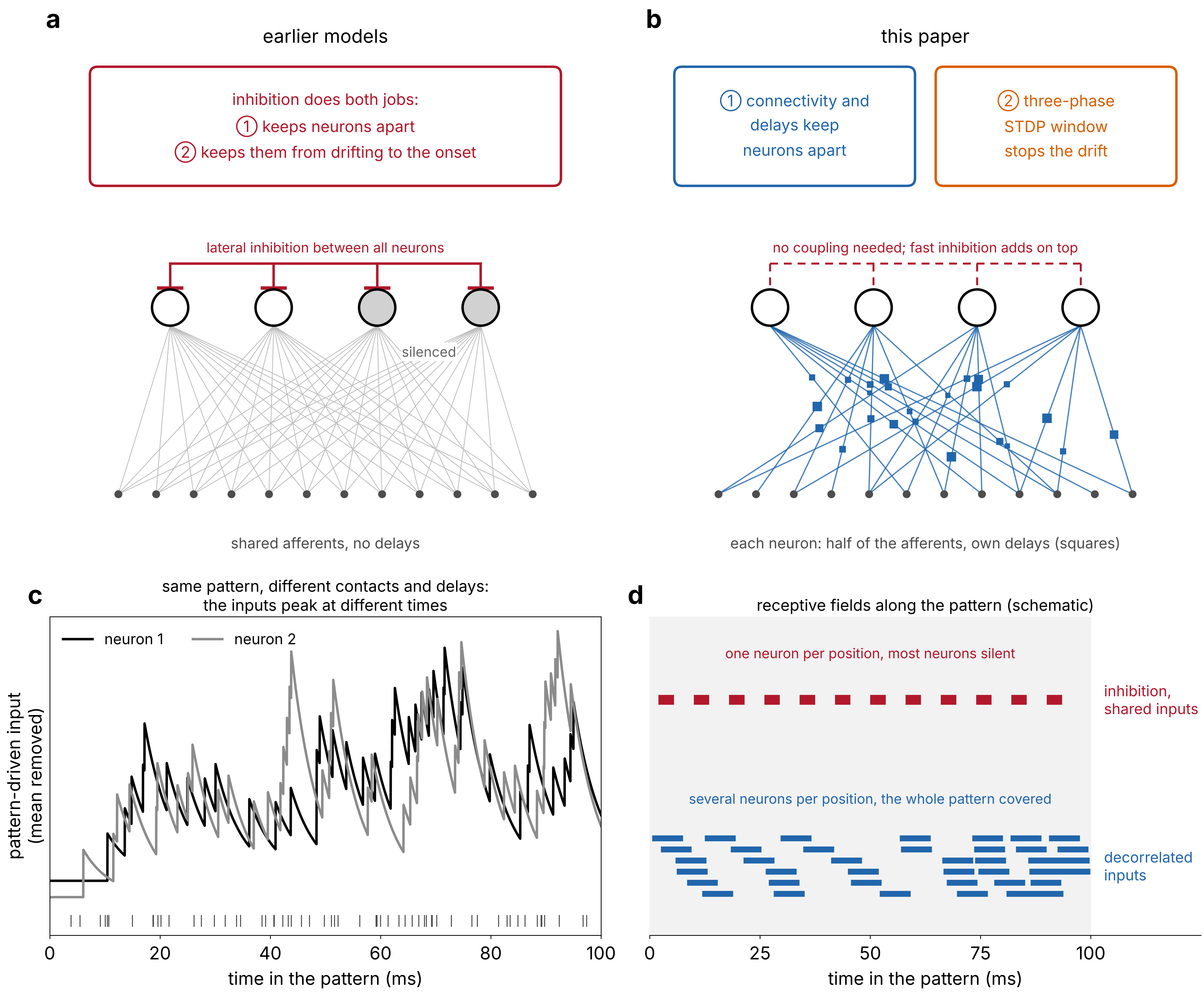}
\caption{\textbf{Two jobs, two mechanisms.} (a) In earlier models the neurons read the same afferents
without delays, and lateral inhibition does two jobs: it keeps the neurons from learning the same
coincidences and keeps the later ones away from the onset of the pattern. (b) Here each neuron reads a
random half of the afferents, each contact with its own fixed delay (squares), and no coupling is needed:
the connectivity keeps the neurons apart and the three-phase STDP window of \citet{Paper1} stops the
drift. Fast lateral inhibition (dashed) is not needed, but adds positions on top
(Section~\ref{sec:inh}). (c) Two untrained neurons reading the same pattern through partly shared
contacts with different delays: their pattern-driven inputs, mean removed, peak at different times.
(d) The outcome, drawn schematically: with inhibition on shared inputs, one neuron per position and most
of the population silent; with decorrelated inputs, several neurons per position and the whole pattern
covered.}
\label{fig:scheme}
\end{figure}

Here we decorrelate the inputs instead. Two features of real connectivity are enough. Each neuron receives
only a fraction of the afferents, and each contact has its own conduction delay. Both are fixed and
random, and neither involves any interaction between the readout neurons. Sparse random convergence
increases the dimension of the representation a population forms \citep{LitwinKumar2017}, sparse
representations are common in sensory pathways \citep{BabadiSompolinsky2014}, and cortical neurons that
share inputs can still fire nearly independently \citep{Ecker2010,Renart2010}. Conduction delays vary from
contact to contact over milliseconds, even within a local circuit \citep{SwadlowWaxman2012,Egger2020}, and
STDP is sensitive to them: delays change which connections it strengthens and which structures it builds
\citep{Gerstner1996,Izhikevich2006,MadadiAsl2017,Ghadiri2026}. \citet{Hunzinger2012} asked how heterogeneous dendritic delays affect which parts of a pattern
independent neurons learn. With pair-based STDP some of their neurons learned later parts, but early in
learning most were selective to the start of the pattern, and diverse learning came with a
resource-dependent plasticity rule they proposed. We keep the standard pair-based rule, with the window
shape and fixed depression that \citet{Paper1} derived for a single neuron, and show that sparse
connectivity and delays then suffice. We first show what a population does
with and without decorrelated inputs, then measure how evenly it divides the pattern, explain the result
with a closed-form expression for the input correlation, test that explanation over a grid of shared
fractions and delay ranges, and combine input decorrelation with lateral inhibition on the same neurons.
Finally we describe the code the population produces: how many channels and spikes it replaces and what
temporal grain it keeps. Figure~\ref{fig:scheme} sets out the division of labour.

The window length in Eq.~\eqref{eq:tstar} also tells how a further stage would behave. The output of the
first stage is sparse and free of background. A second stage that reads it receives a lower input density,
and if its membrane is slower its window is longer. A hierarchy of windows can therefore arise from
convergence and slower integration, without delay lines. This matters for the ordering of events. Storing
the order of items spread over 100~ms with delays alone would require delays spread over tens of
milliseconds within a local circuit, which is not plausible. We do not address order in this paper; we
return to it in the Discussion.

\section{Results}

\subsection{Neurons and conditions}

Every neuron in this paper is the neuron of \citet{Paper1}: a leaky integrate-and-fire neuron with
threshold $\theta=1$, reset to zero, a refractory period of 2~ms, a membrane time constant drawn uniformly
between 10 and 20~ms, $\wmax=0.1$ so that $k=10$, a three-phase additive STDP window with its crossing at
8~ms, which is the first feature of the plasticity profile derived in \citet{Paper1}, an output term $\wout=-A_+/10$, and a balanced private background with a standard deviation of
$0.05\theta$ (Methods). Each neuron sees 1000 afferents firing at 2~Hz and a frozen pattern of 100~ms that
carries, on average, 232 spikes on those afferents. For this density Eq.~\eqref{eq:tstar} gives
$\tstar\approx5$~ms, and in the notation of \citet{Paper1} the slack is about $+1.4$~ms, so nearly every
neuron learns.

The only new ingredients are which afferents each neuron reads and with what delay. We compare four
conditions. In the first two, all neurons read the same 1000 afferents. In the last two, the input has 2000
afferents and each neuron reads a random half of them. In each pair, the contacts either have no delay or a
fixed delay drawn uniformly between 0 and 10~ms. Because each neuron always reads 1000 afferents with the
same density, every neuron is statistically the paper 1 neuron; only the overlap between neurons and the
timing of their shared inputs change. There are no connections between the neurons. We trained 200
neurons on each of five patterns per condition for 900~s.

\subsection{A representative simulation}

\begin{figure}[tbp]
\centering
\includegraphics[width=\linewidth]{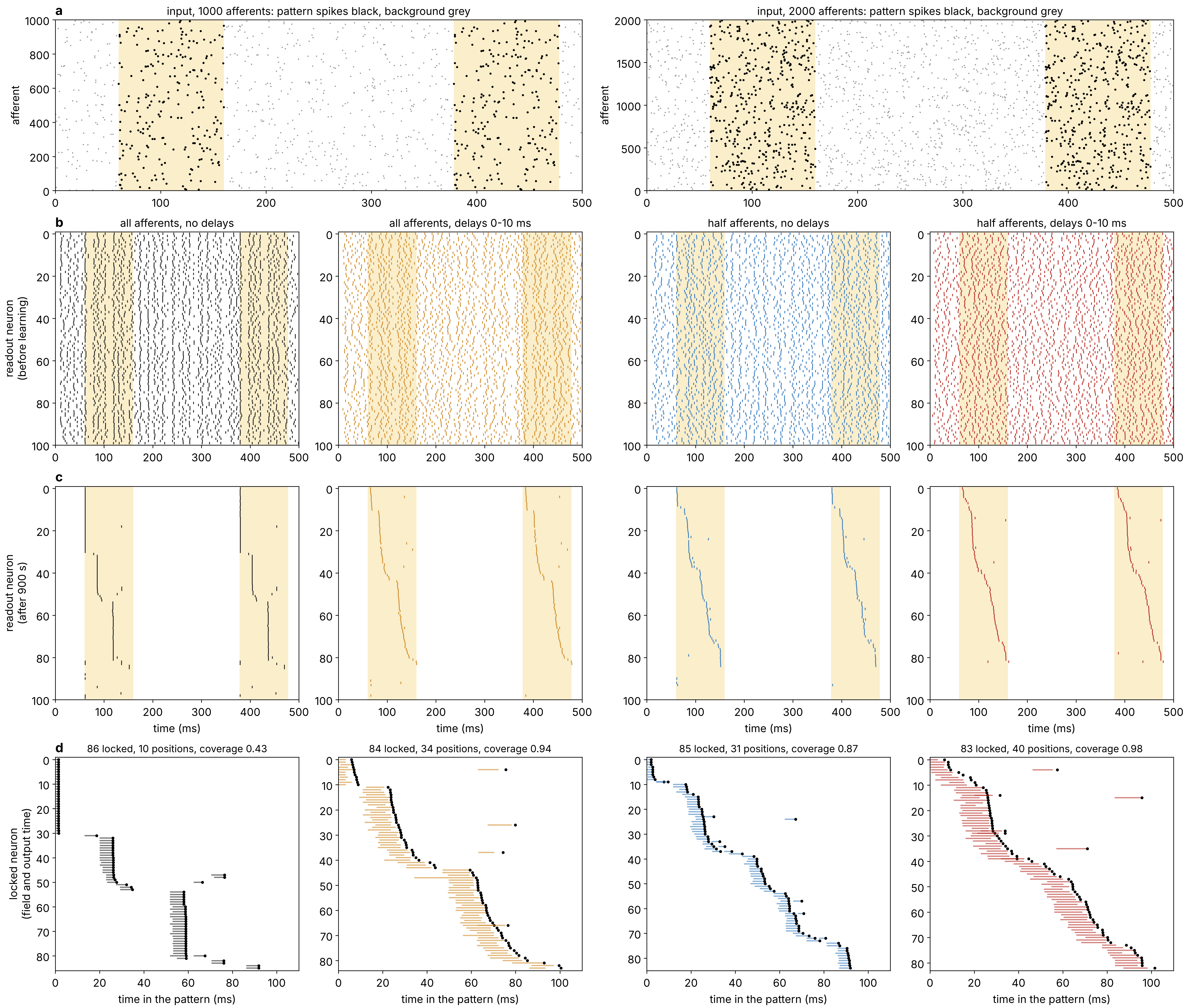}
\caption{\textbf{A representative simulation.} One frozen pattern of 100~ms, 100 uncoupled neurons per
condition, 900~s of learning. (a) Input during 500~ms of a test stream, with two presentations of the
pattern (shaded): pattern spikes in black and background in grey, for 1000 afferents (left) and 2000
afferents (right). (b) Readout spikes during the same 500~ms before learning and (c) after learning,
neurons sorted by their learned position. (d) For each locked neuron, its receptive field (coloured bar:
the span of pattern time of the spikes that carry it to threshold) and its output time (black dot).}
\label{fig:examples}
\end{figure}

Figure~\ref{fig:examples} shows one simulation of 100 neurons per condition on the same pattern. Before
learning, the neurons fire irregularly at high rates in and out of the pattern. With all afferents and no
delays, their firing is visibly synchronous: vertical stripes run through the raster, because the neurons
receive nearly the same input (Fig.~\ref{fig:examples}b, first panel). After 900~s, the neurons in every
condition fire about once per presentation and are silent outside it (Fig.~\ref{fig:examples}c).

What they learn differs sharply. With all afferents and no delays, the 86 locked neurons fall into a few
groups: 31 fire together at the onset of the pattern, where it happens to carry a dense group of 13 spikes
within 2~ms, and most of the others fire at about 25 and about 58~ms. Each neuron's receptive field, the
stretch of pattern time from which come the spikes that carry it to threshold, is about 5~ms long, and the
groups leave most of the pattern unread: the fields cover 43\% of it (Fig.~\ref{fig:examples}d, first
panel). With delays, half of the afferents or both, the locked neurons form a staircase across the whole
pattern, with 31 to 40 distinct positions and a coverage of 0.87 to 0.98.

\subsection{Sparse afferents and delays divide the pattern}

\begin{figure}[tbp]
\centering
\includegraphics[width=\linewidth]{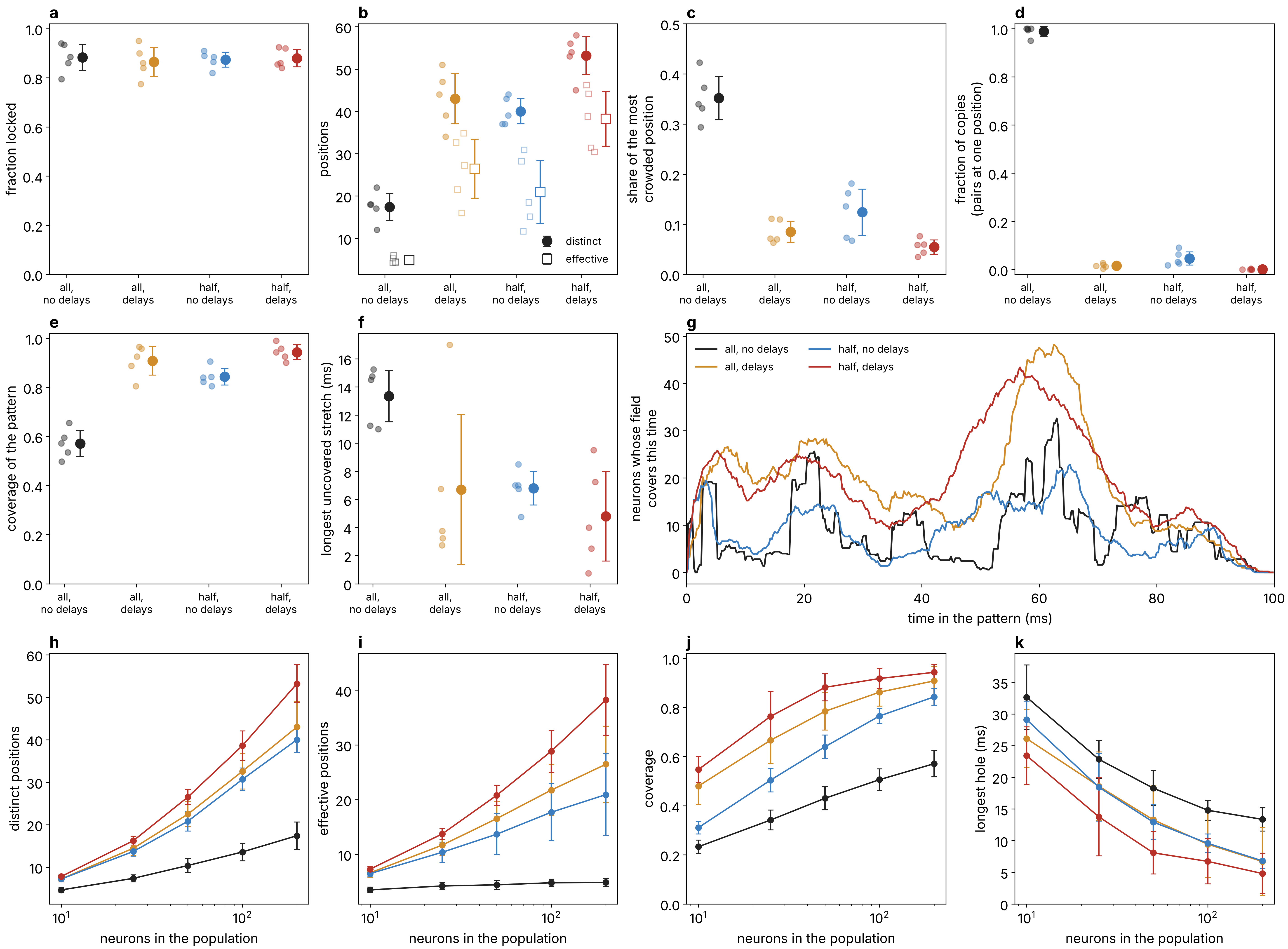}
\caption{\textbf{How the four input conditions divide the pattern.} Five patterns, 200 neurons each.
Small dots: single patterns; large markers: mean $\pm$ SD. (a) Fraction of neurons locked. (b) Distinct
positions (filled) and effective positions (open). (c) Share of the locked neurons at the most crowded
position. (d) Fraction of copies among pairs at one position. (e) Coverage of the pattern. (f) Longest
stretch of the pattern covered by no field. (g) Number of neurons whose field covers each moment of the
pattern, averaged over patterns. (h--k) Distinct positions, effective positions, coverage and longest
hole against the number of neurons, from 20 random subsets per size; mean $\pm$ SD over patterns.}
\label{fig:stats}
\end{figure}

Over five patterns the picture is the same (Fig.~\ref{fig:stats}, Table~\ref{tab:decor}). The fraction of
neurons that learn is 0.86 to 0.88 in every condition, as expected for neurons that are individually
identical (Fig.~\ref{fig:stats}a). Coverage alone does not describe how the population divides the pattern,
because many neurons at one position cover no more than one neuron there. We therefore also measure how
evenly the neurons spread: the number of distinct positions, the effective number of positions (the
inverse participation ratio of neurons over positions, which equals the number of positions when each
holds the same number of neurons), the share of the most crowded position, and the longest stretch of the
pattern that no field covers.

With all afferents and no delays, 200 neurons hold $17\pm3$ distinct positions but only $4.9\pm0.7$
effective ones; the most crowded position holds 35\% of the locked neurons; 99\% of the pairs at one
position are copies, sharing on average 90\% of their driving spikes; the coverage is $0.57\pm0.05$, and
holes of $13\pm2$~ms remain (Fig.~\ref{fig:stats}b--f). Adding neurons adds distinct positions but not
effective ones, which stay near 5 from 25 to 200 neurons (Fig.~\ref{fig:stats}h,i): new neurons join the
existing groups.

Either remedy alone removes the copies. With delays, or with half of the afferents, 2 to 5\% of the pairs at
one position are copies, the effective number of positions rises to $21$ to $26$, and the coverage to 0.84
to 0.91. With both, there are no copies, $53\pm4$ distinct and $38\pm6$ effective positions, the most crowded
position holds $5\pm1\%$ of the neurons, the coverage is $0.94\pm0.03$ and the longest hole is $5\pm3$~ms. The
depth of coverage along the pattern, the number of neurons whose field covers each moment, is also most
even with both remedies (Fig.~\ref{fig:stats}g). All four populations have no false alarms.

The integration window of the neurons, measured from their earliest driving spike to their output spike, is
4.7 to 5.0~ms in all conditions, as Eq.~\eqref{eq:tstar} predicts. Without delays the receptive field in
pattern time equals this window, about 4.5~ms. With delays it is about 10~ms, because the spikes that
arrive together within the window left the afferents at times spread by the delays. Delays therefore
lengthen each neuron's field in pattern time without lengthening its integration window.

About 80\% of the neurons stay locked when every pattern spike is jittered by 1~ms, in every condition
(Table~\ref{tab:decor}). The short post-before-pre potentiating lobe of \citet{Paper1}, the third feature
of its profile, which keeps spare inputs arriving just after the output spike and has a counterpart at
CA3 synapses \citep{Mishra2016}, raises this to 0.90 and 0.91 without changing how the population divides
the pattern (Supplementary Information S1).

The coverage approaches its limit early. With both remedies, 50 neurons cover $0.88$ of the pattern and
100 cover $0.92\pm0.04$, against $0.51$ for 100 neurons without either remedy (Fig.~\ref{fig:stats}j). A
population of 100 neurons is enough for one pattern of 100~ms, and we use this size below.

\begin{table}[tbp]
\centering
\small
\caption{\textbf{Input decorrelation divides the pattern.} Mean $\pm$ SD over five patterns, 200
independent neurons each, 900~s of learning. Positions are first reproducible output times merged within
1~ms; effective positions are the inverse participation ratio of locked neurons over positions; a copy is
a pair of neurons at one position that share at least half of their driving pattern spikes; coverage is
the fraction of the pattern inside at least one receptive field.}
\label{tab:decor}
\begin{tabular}{lcccc}
\toprule
& all, no delays & all, delays & half, no delays & half, delays\\
\midrule
fluctuation correlation (theory) & 0.743 (0.743) & 0.596 (0.598) & 0.363 (0.371) & 0.290 (0.299)\\
pattern-profile correlation & $0.67\pm0.03$ & $0.37\pm0.05$ & $0.37\pm0.11$ & $0.25\pm0.11$\\
locked & $0.88\pm0.05$ & $0.86\pm0.06$ & $0.87\pm0.03$ & $0.88\pm0.04$\\
distinct positions & $17.4\pm3.2$ & $43.0\pm6.0$ & $40.0\pm3.0$ & $53.2\pm4.5$\\
effective positions & $4.9\pm0.7$ & $26.5\pm7.0$ & $20.9\pm7.5$ & $38.2\pm6.4$\\
share of the most crowded position & $0.35\pm0.04$ & $0.09\pm0.02$ & $0.12\pm0.05$ & $0.05\pm0.01$\\
copies & $0.99\pm0.02$ & $0.02\pm0.01$ & $0.05\pm0.03$ & $0.00\pm0.00$\\
shared driving spikes & $0.90\pm0.04$ & $0.25\pm0.01$ & $0.27\pm0.02$ & $0.11\pm0.01$\\
coverage & $0.57\pm0.05$ & $0.91\pm0.06$ & $0.84\pm0.03$ & $0.94\pm0.03$\\
longest hole (ms) & $13.4\pm1.8$ & $6.7\pm5.3$ & $6.8\pm1.2$ & $4.8\pm3.2$\\
integration window (ms) & $4.8\pm0.5$ & $5.0\pm0.2$ & $4.7\pm0.2$ & $4.8\pm0.2$\\
receptive field in pattern time (ms) & $4.5\pm0.4$ & $9.8\pm0.6$ & $4.5\pm0.2$ & $10.0\pm0.4$\\
locked under 1~ms jitter & $0.78\pm0.10$ & $0.79\pm0.06$ & $0.80\pm0.03$ & $0.81\pm0.03$\\
false alarms (Hz) & 0 & 0 & 0 & 0\\
\bottomrule
\end{tabular}
\end{table}

\subsection{Why: the correlation of the input}

\begin{figure}[tbp]
\centering
\includegraphics[width=\linewidth]{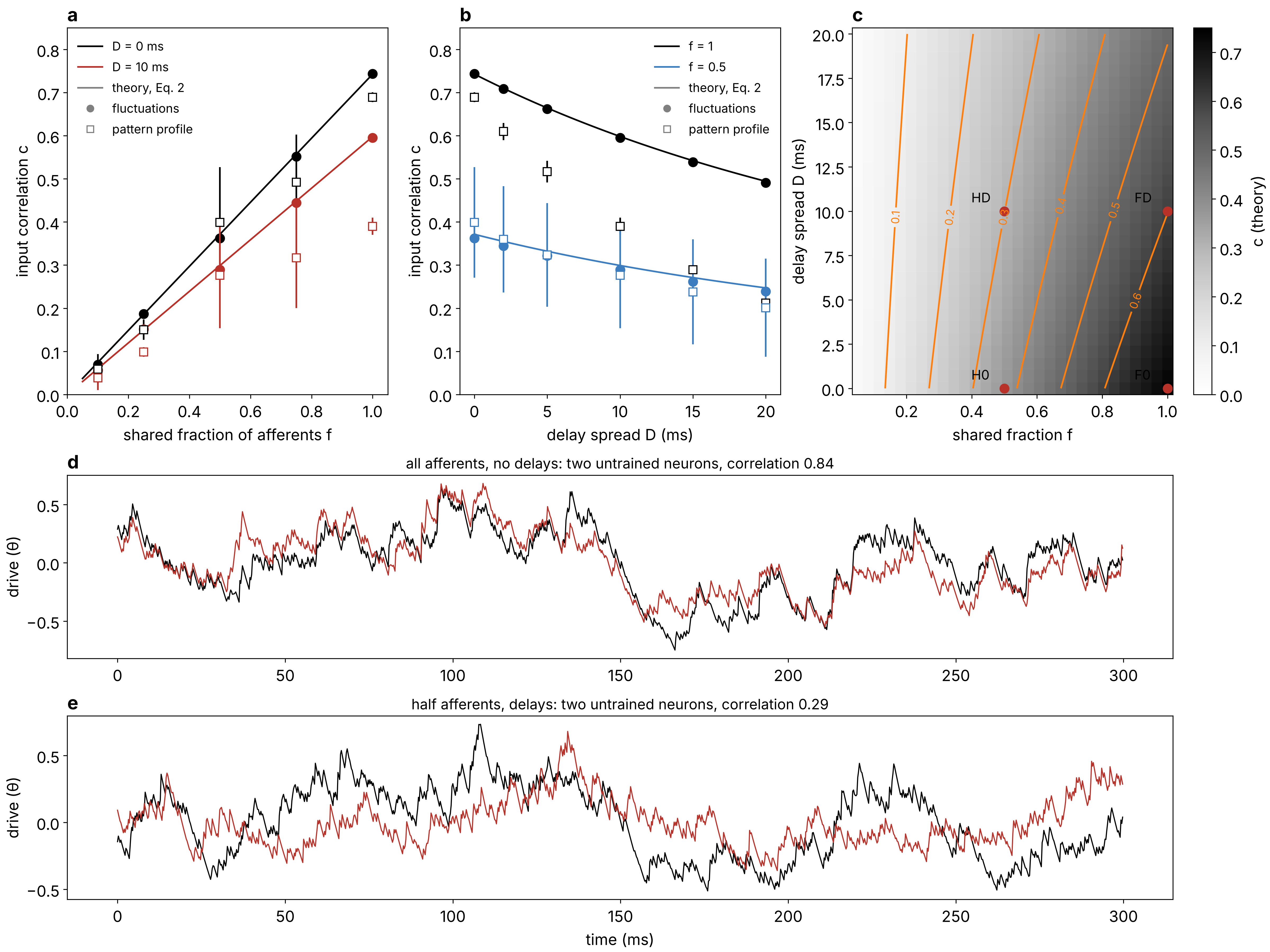}
\caption{\textbf{Input correlation of two untrained neurons.} Each neuron reads 1000 afferents at 2~Hz;
a shared fraction $f$ is obtained by drawing them from $1000/f$ afferents. (a) Correlation against $f$ for
delay spreads of 0 and 10~ms: theory of Eq.~\eqref{eq:corr} (lines), fluctuations on pure background (filled
circles, 40 neurons) and pattern-profile correlation (open squares, mean and SD over three patterns).
(b) The same against the delay spread $D$ for $f=1$ and $0.5$. (c) Theory on the $(f,D)$ plane with
contours; dots mark the four conditions. (d, e) Drive of two untrained neurons on the same background with
all afferents and no delays (d) and half afferents with delays (e), mean removed.}
\label{fig:theory}
\end{figure}

The drive of neuron $i$ is $I_i(t)=\sum_j w_{ij}\,x_j(t-d_{ij})$, filtered by the membrane. For Poisson
afferents and weights drawn independently for each neuron, only the afferents the two neurons share
contribute to the covariance of their drives. The correlation is
\begin{equation}
c = f\,\frac{\langle w\rangle^2}{\langle w^2\rangle}\,\langle g\rangle, \qquad
g = \frac{2\sqrt{\tau_1\tau_2}}{\tau_1+\tau_2}\,e^{-\Delta/\tau_\mathrm{e}},
\label{eq:corr}
\end{equation}
where $f$ is the fraction of a neuron's afferents that the other neuron also reads, $\Delta$ is the
difference of the two delays on a shared afferent, and $\tau_\mathrm{e}$ is the membrane time constant of
the neuron that receives the spike first (Methods). For uniform initial weights
$\langle w\rangle^2/\langle w^2\rangle = 3/4$, so with all afferents and no delays $c=0.74$: the drives of
two untrained neurons are almost the same signal (Fig.~\ref{fig:theory}d). Measured on pure background, the
correlation matches Eq.~\eqref{eq:corr} to within 0.01 for shared fractions from 0.1 to 1 and delay
spreads from 0 to 20~ms (Fig.~\ref{fig:theory}a,b). Shared input is the classic source of
correlated output in unconnected neurons \citep{delaRocha2007}, and STDP is itself sensitive to input
correlations \citep{Gutig2003,Bolhasani2013}; here the correlation that matters is the one that decides
which coincidences the neurons learn. It is linear in $f$ and falls slowly with $D$: a spread
of 20~ms reduces it by only a third, because the membrane filter of 10 to 20~ms smooths over most of the
delay differences. Lowering the shared fraction is therefore the stronger of the two knobs
(Fig.~\ref{fig:theory}c).

These are correlations of the background fluctuations. Whether neurons prefer the same moments of the
pattern depends on the drive the frozen pattern itself produces. We measured the correlation of these
drive profiles after removing the common rise at the pattern onset (Methods). It follows the fluctuation
correlation when only the shared fraction changes, but delays reduce it more: with all afferents and a
spread of 20~ms it is 0.21, against 0.49 for the fluctuations (Fig.~\ref{fig:theory}b). The profile is
correlated over a single pattern of 100~ms, so it keeps only the faster components of the drive, and these
are the ones a shift of a few milliseconds decorrelates. This is why delays alone divide the pattern as well
as halving the connectivity does (Table~\ref{tab:decor}): the two leave fluctuation correlations of 0.60
and 0.36 but the same profile correlation, 0.37.

\begin{figure}[tbp]
\centering
\includegraphics[width=\linewidth]{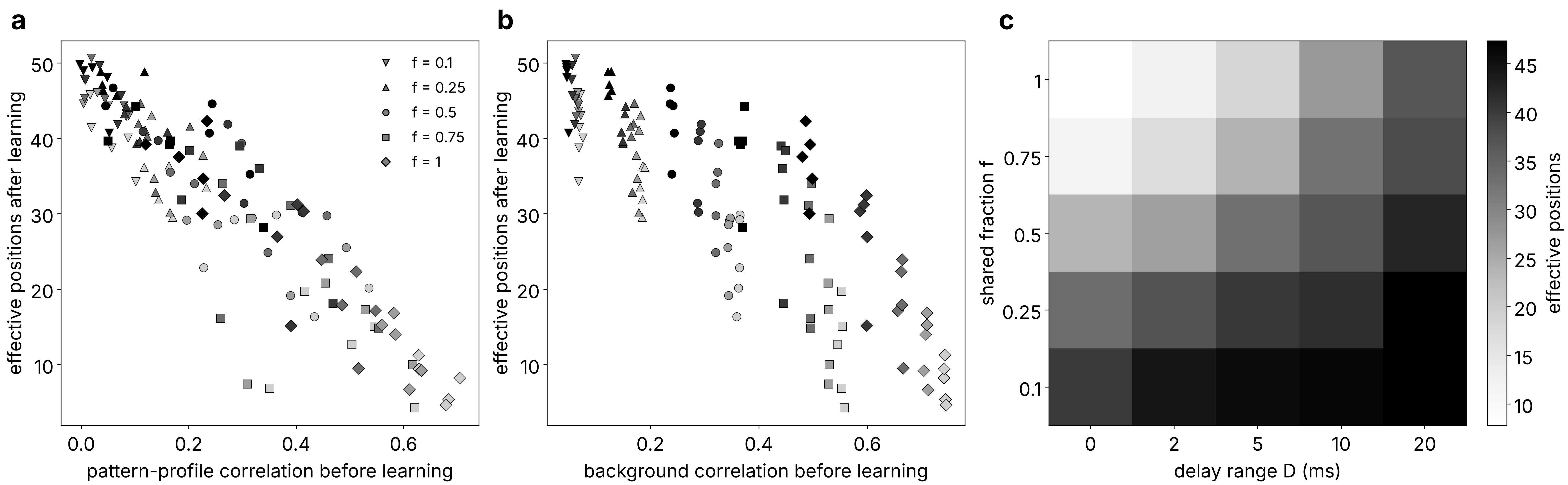}
\caption{\textbf{The correlation of the pattern-driven input predicts how a population divides the
pattern.} Shared fraction $f\in\{0.1,0.25,0.5,0.75,1\}$ (marker) and delay range
$D\in\{0,2,5,10,20\}$~ms (shade, light to dark); 200 uncoupled neurons per pattern, five patterns,
300~s of training.
(a) Effective positions after learning against the pattern-profile correlation before learning, one point
per condition and pattern. (b) The same against the background correlation. (c) Mean effective positions
on the $(f,D)$ grid.}
\label{fig:sweep}
\end{figure}

If the profile correlation is what decides the outcome, the effective number of positions should follow it
across any combination of the two knobs. We swept the shared fraction $f$ over 0.1, 0.25, 0.5, 0.75 and 1
and the delay range $D$ over 0, 2, 5, 10 and 20~ms, with 200 neurons per pattern on five patterns
(Fig.~\ref{fig:sweep}). Plotted against the profile correlation before learning, the 125 populations fall
on one falling band, whatever combination of $f$ and $D$ produced that correlation; plotted against the
background correlation they separate by shared fraction. The rank correlation of the effective number of
positions is $-0.91$ with the profile correlation and $-0.85$ with the background correlation. The two
correlations disagree most when delays are long and the shared fraction is high, and there the profile
correlation is the one that predicts the outcome. With all afferents and delays of up to 20~ms the
background correlation is 0.49 and the profile correlation 0.20, and the population settles on 37
effective positions. With half of the afferents and no delays the background correlation is lower, 0.36,
but the profile correlation is higher, 0.37, and the population settles on only 24. Delays matter most when
the neurons share many afferents: at $f=1$ they raise the effective number of positions from 8 to 37, at
$f=0.1$ from 40 to 47. Copies disappear below a profile correlation of about 0.4, and the effective number
keeps rising as the profile correlation falls, to 39 to 51 below 0.1. The band has a width: at profile
correlations between 0.3 and 0.55 single patterns range from 7 to 36 effective positions, partly because
the profile correlation of one pattern, measured on 40 neurons, varies by about 0.1 from pattern to
pattern. The closed-form background correlation of Eq.~\eqref{eq:corr} matched the measured one to within
0.013 in all 25 conditions.

\subsection{The STDP window keeps the neurons apart in time}

Input decorrelation stops neurons from copying each other, but it does not say where each neuron settles.
Under the plain exponential window the growth zone, the range of lags over which an input gains more than
the fixed depression removes, is about 18~ms, much longer than $\tstar\approx5$~ms, and every single
neuron's latency drifts to the onset of the pattern \citep{Paper1}. A decorrelated population should then
gather at the onset again. We tested this on the first 100 neurons of each pattern, with the window replaced
by the plain exponential and nothing else changed (Table~\ref{tab:window}). With half of the afferents and
delays, the neurons still do not copy each other, but 54\% of them have their first response in the first
10~ms of the pattern, against 7\% under the three-phase window; the effective number of positions falls
from 28 to 6, and each neuron fires 3.6 times per presentation instead of once. The coverage stays at 0.92,
but only because the bursts of each neuron add fields: the sparse code of one event per neuron is lost.
With all afferents and no delays, the plain window brings 91\% of the neurons into the first 10~ms and
leaves 1.4 effective positions. The three-phase window is therefore what lets input decorrelation produce a
staircase. In \citet{Masquelier2009} the lateral inhibition did both jobs, decorrelating the neurons and
keeping the later ones away from the onset; here the synapse does the second and the input does the first.

Under the three-phase window the latency of a single neuron still creeps slowly \citep{Paper1}. To see
whether the staircase holds, we continued training the same neurons to 3600~s (Table~\ref{tab:window}).
With half of the afferents and delays, the effective number of positions goes from 28.8 at 900~s to 27.6 at
3600~s, the coverage from 0.94 to 0.92 and the longest hole from 5 to 8~ms, and the fraction of neurons in
the first 10~ms stays at 6 to 7\%. The creep is visible in single neurons: between 900 and 3600~s a quarter
of them move earlier by more than 2~ms, and the median position moves from 53 to 47~ms, but the neurons
do not gather at the onset. With all afferents and no delays the creep merges the groups further, from 4.8
to 3.8 effective positions and from 0.50 to 0.42 coverage.

\begin{table}[tbp]
\centering
\small
\caption{\textbf{The three-phase window keeps the decorrelated neurons apart, and the division holds.}
First 100 neurons of each of the five patterns, mean $\pm$ SD over patterns. Top: plain exponential and
three-phase window after 900~s. Bottom: three-phase window, the same neurons trained to 900 and 3600~s on
one continuous stream. ``All'': all 1000 afferents, no delays; ``half'': a random half of 2000 afferents,
delays $U(0,10)$~ms. First response: the first reproducible output time of a locked neuron.}
\label{tab:window}
\begin{tabular}{llcccccc}
\toprule
input & window, time & effective & copies & coverage & longest & first response & spikes per\\
 & & positions & & & hole (ms) & $<10$~ms & presentation\\
\midrule
all & plain, 900~s & $1.4\pm0.3$ & 1.00 & $0.71\pm0.10$ & $23\pm11$ & 0.91 & 3.6\\
all & three-phase, 900~s & $5.0\pm0.9$ & 0.99 & $0.49\pm0.03$ & $15\pm2$ & 0.19 & 1.0\\
half & plain, 900~s & $6.4\pm1.3$ & 0.00 & $0.92\pm0.05$ & $7\pm5$ & 0.54 & 3.6\\
half & three-phase, 900~s & $28.3\pm6.0$ & 0.00 & $0.92\pm0.03$ & $7\pm4$ & 0.07 & 1.0\\
\midrule
all & three-phase, 900~s & $4.8\pm0.5$ & 0.99 & $0.50\pm0.04$ & $15\pm2$ & 0.19 & 1.0\\
all & three-phase, 3600~s & $3.8\pm0.5$ & 1.00 & $0.42\pm0.04$ & $18\pm5$ & 0.21 & 1.0\\
half & three-phase, 900~s & $28.8\pm5.1$ & 0.00 & $0.94\pm0.04$ & $5\pm4$ & 0.06 & 1.0\\
half & three-phase, 3600~s & $27.6\pm4.2$ & 0.00 & $0.92\pm0.04$ & $8\pm4$ & 0.07 & 1.0\\
\bottomrule
\end{tabular}
\end{table}

\subsection{Input decorrelation and lateral inhibition are complementary}
\label{sec:inh}

The established way to stop neurons from copying each other is lateral inhibition on their outputs
\citep{Masquelier2009}. To compare the two remedies on the same neuron, we simulated populations of 100
neurons reading the same 1000 afferents without delays, in which every output spike gives every other neuron
an instantaneous inhibitory kick of size $J$ that decays with the receiving neuron's membrane (Methods).
With $J=0$ the same code reproduces the uncoupled population: 90\% of the neurons lock, at $4.5\pm0.4$
effective positions, and 97\% of the pairs at one position are copies.

\begin{figure}[tbp]
\centering
\includegraphics[width=\linewidth]{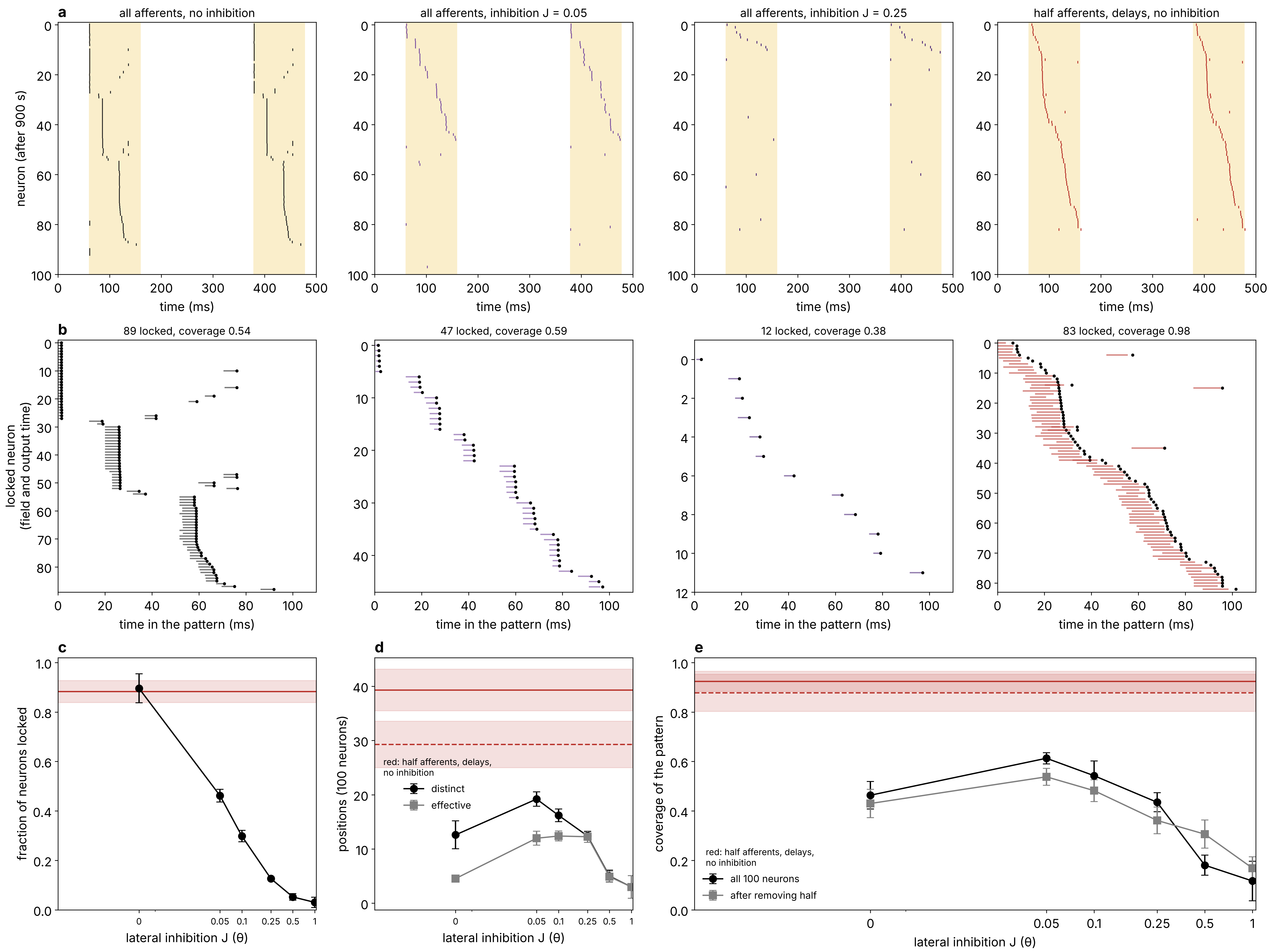}
\caption{\textbf{Output decorrelation by lateral inhibition against input decorrelation.} Inhibition decays with the receiving membrane; 100 neurons,
900~s of learning. (a) Spikes after learning during 500~ms of a test stream for one pattern: all afferents
without inhibition, with inhibition $J=0.05\theta$ and $J=0.25\theta$, and half afferents with delays
without inhibition. (b) Receptive fields and output times of the locked neurons. (c) Fraction of neurons
locked, (d) distinct and effective positions and (e) coverage with all 100 neurons and after removing half of
them, against $J$; mean $\pm$ SD over five patterns. The red lines and bands are the uncoupled population
with half afferents and delays at the same size (solid: distinct positions and full coverage; dashed:
effective positions and coverage after removing half).}
\label{fig:inh}
\end{figure}

Inhibition does what it is meant to do: it separates the neurons in time (Fig.~\ref{fig:inh}a,b). With
$J=0.25\theta$ the population reproduces the stacking of \citet{Masquelier2009}: $12.4\pm0.8$ neurons lock,
each at its own position about 8~ms after the previous one, with no copies. But most of the population is
lost: 72 of the 100 neurons are silent after learning, and the rest respond too unreliably to lock. The positions are limited by the time the
inhibition takes to decay, not by the number of neurons, and the coverage is $0.43\pm0.04$. Stronger
inhibition silences even more neurons and covers less; weaker inhibition locks more neurons but no longer
separates them. At $J=0.05\theta$, 46\% of the neurons lock at about 12 effective positions, and 92\% of the
pairs at one position are again copies. Over the whole range of $J$ the coverage peaks at $0.61\pm0.02$
(Fig.~\ref{fig:inh}c--e).

The uncoupled population with half of the afferents and delays, at the same size, locks 88\% of its
neurons at $39\pm4$ distinct and $29\pm4$ effective positions and covers $0.92\pm0.04$ of the pattern.
When half of its neurons are removed after learning, it still covers $0.88\pm0.08$, because every position
is held by several neurons. The inhibited populations lose more of their smaller coverage, from 0.43 to
0.36 at $J=0.25\theta$, even though the remaining neurons, released from the inhibition of the removed
ones, partly take over.

This comparison changed two things at once, the input and the coupling, and it tied the decay of the
inhibition to the membrane, which is what limits the positions of the inhibited population. We therefore
crossed the two inputs, all afferents without delays and half of 2000 afferents with delays, with
inhibition of size $J=0$, $0.05$ or $0.25\theta$ that decays either with the receiving membrane or with a
time constant of 2~ms, on a new simulator that advances all neurons in strict time order
(Table~\ref{tab:factorial}; Methods). Within an input condition every cell started from the same neurons,
weights and contacts. The cells with inhibition decaying with the membrane reproduce the results above.

Fast inhibition is much more effective than inhibition that decays with the membrane. On shared inputs at
$J=0.25\theta$ it locks half of the neurons instead of 13\%, raises the effective number of positions from
11 to 26 and the coverage from 0.44 to 0.81. It does not stop the copies: 88\% of the pairs of neurons at one
position still share their driving spikes. Neurons that read the same afferents without delays cross
threshold on the same input spike, and an inhibition that follows a spike comes too late to separate them;
only inputs that differ can. Decorrelated inputs alone outperform the best inhibition tested on shared
inputs on every measure, with more neurons locked, no copies, a higher coverage, 0.96, and a coverage of 0.91
after half of the neurons are removed. The two mechanisms add up: decorrelated inputs with fast inhibition
at $J=0.25\theta$ give 42 effective positions and cover 0.99 of the pattern, and with $J=0.05\theta$ they keep
85\% of the neurons locked at 37 effective positions. Inhibition that decays with the membrane harms the
decorrelated population, which loses most of its locked neurons at $J=0.25\theta$.

\begin{table}[tbp]
\centering
\small
\caption{\textbf{Input decorrelation and lateral inhibition.} 100 neurons per population, 300~s of training,
mean $\pm$ SD over five patterns. ``All'': all 1000 afferents, no delays; ``half'': a random half of 2000 afferents, delays
$U(0,10)$~ms. Inhibition of size $J$ decays with the receiving membrane ($\tau_m$) or with 2~ms. Copies: the
fraction of pairs at one position whose driving spikes overlap by a Jaccard index of at least 0.5.
Half removed: coverage after removing a random half of the neurons.}
\label{tab:factorial}
\begin{tabular}{lllccccc}
\toprule
input & $J$ ($\theta$) & decay & locked & effective & copies & coverage & half\\
 & & & & positions & & & removed\\
\midrule
all & 0 & -- & $0.88\pm0.06$ & $6.7\pm2.8$ & 0.97 & $0.49\pm0.04$ & $0.45\pm0.05$\\
all & 0.05 & $\tau_m$ & $0.47\pm0.02$ & $14.1\pm1.0$ & 0.95 & $0.63\pm0.07$ & $0.59\pm0.09$\\
all & 0.05 & 2~ms & $0.71\pm0.04$ & $14.1\pm1.1$ & 0.92 & $0.68\pm0.07$ & $0.57\pm0.03$\\
all & 0.25 & $\tau_m$ & $0.13\pm0.02$ & $11.5\pm2.4$ & 0.38 & $0.44\pm0.07$ & $0.42\pm0.04$\\
all & 0.25 & 2~ms & $0.52\pm0.05$ & $26.0\pm2.5$ & 0.88 & $0.81\pm0.05$ & $0.67\pm0.04$\\
\midrule
half & 0 & -- & $0.91\pm0.02$ & $29.7\pm3.4$ & 0.00 & $0.96\pm0.03$ & $0.91\pm0.06$\\
half & 0.05 & $\tau_m$ & $0.64\pm0.02$ & $34.5\pm1.7$ & 0.00 & $0.98\pm0.03$ & $0.91\pm0.06$\\
half & 0.05 & 2~ms & $0.85\pm0.03$ & $36.8\pm2.8$ & 0.00 & $0.96\pm0.05$ & $0.94\pm0.04$\\
half & 0.25 & $\tau_m$ & $0.24\pm0.00$ & $21.4\pm1.9$ & 0.00 & $0.94\pm0.03$ & $0.80\pm0.05$\\
half & 0.25 & 2~ms & $0.73\pm0.02$ & $41.9\pm1.3$ & 0.00 & $0.99\pm0.00$ & $0.92\pm0.05$\\
\bottomrule
\end{tabular}
\end{table}

\subsection{What the population keeps and what it discards}

The trained population is a compressed code of the pattern, in the sense that it replaces many channels
and spikes by few; how much information about different patterns it preserves we have not measured. With both remedies, 2000 afferent channels
carrying 464 pattern spikes and 400 background spikes per 100~ms are replaced by 200 neurons that emit
$196\pm10$ spikes per presentation and none outside it. The driving spikes of these neurons include
$87\pm5\%$ of all pattern spikes, against $54\pm7\%$ with all afferents and no delays. Each output spike
stands for the coincidence of about a dozen pattern spikes inside an integration window of about 5~ms, and
the order of those spikes within the window does not matter to the neuron.

The temporal grain of the code is not the width of the receptive field. Because the fields of different
neurons are offset, distinct positions are about 2~ms apart with 200 neurons, and each output spike is
reproducible within $\pm1$~ms. The size of the population sets the grain: 10 neurons hold about 8
positions, one every 13~ms, while 200 hold about 53 (Fig.~\ref{fig:stats}h). A small population trades
temporal resolution for compactness; a large one keeps the resolution and adds redundancy.

\section{Discussion}

\paragraph{Two places to decorrelate.} Lateral inhibition makes neurons respond differently by letting
them interact; sparse afferents and delays make them receive different input. The two are not
alternatives. Input decorrelation is enough on its own: it uses almost every neuron, places them densely
and evenly, holds each position with three to four neurons so that the code survives the loss of half of
them, needs no wiring between the readout neurons, and lets every neuron learn in parallel and locally.
Inhibition cannot replace it, because neurons that read the same afferents without delays cross threshold
on the same input spike, before any inhibition arrives, and so remain copies however fast the inhibition
is. Fast inhibition added to decorrelated inputs, in turn, places the neurons more densely still. Its
time course matters: inhibition that decays with the membrane silences most of the population, and its
coverage is limited by that decay time. In the brain,
convergence is sparse and conduction and dendritic delays vary from contact to contact, so the ingredients
are present without further assumptions. Inhibition in the earlier scheme also held the neurons away from
the onset of the pattern; with the three-phase window the synapse does this, and with the classical window
input decorrelation alone is not enough (Table~\ref{tab:window}).

\paragraph{A first stage of temporal compression.} A neuron that has learned a pattern replaces the
coincidence of about $\lambda\tstar$ spikes by one spike. The population replaces a dense, noisy,
high-dimensional input by a sparse sequence of labelled events, keeping their timing to a millisecond but
not the order of spikes inside each event. This is the operation the hierarchy of temporal receptive
windows calls for \citep{Hasson2008,Lerner2011,Murray2014}.

\paragraph{Longer windows at later stages.} Eq.~\eqref{eq:tstar} gives the window of a neuron as a
function of its input density and membrane time constant. For large $\rho$ it reduces to
$\tstar\approx k/\lambda$, the time needed to collect $k$ coincident inputs. The output of the first
stage is sparse and free of background, so a second stage that pools it receives a lower density, and if
its membrane is slower, its window is longer. A neuron with $\tau_m=30$~ms reading 50 first-stage neurons that fire once per 100~ms
presentation receives $\lambda=0.5$ spikes per ms; with $k=10$ it has $\rho=1.5$ and
$\tstar=30\ln3\approx33$~ms. A hierarchy of windows can therefore come
from convergence and slower integration, with intrinsic timescales that increase along the hierarchy
\citep{Murray2014}. This is a prediction of the single-neuron theory that a two-stage simulation can test.
The same theory says what such a stage needs from its plasticity. A neuron learns reliably only if the growth
zone of its window exceeds its $\tstar$ by about a millisecond \citep{Paper1}, so a second stage with $\tstar$
of about 33~ms needs potentiation that lasts to about that lag, much later than the 8~ms crossing that suits
the first stage. Crossings of 15 to 25~ms, as measured in hippocampal slices
\citep{Nishiyama2000,WittenbergWang2006}, lie in between; the prediction is that the lag at which
potentiation turns into depression grows along a hierarchy of temporal windows. Whether the events of one
stage reach the next reliably depends on how activity propagates through feedforward and feedback
connections \citep{Bayati2015,Rezaei2020}.

\paragraph{A coarse-graining step.} Each stage replaces a block of fine-grained events by one
coarse-grained variable, which resembles a renormalization-group step \citep{Meshulam2019}; whether
repeated stages reach a self-similar regime is a question for a multi-stage simulation, and we do not
pursue the analogy here.

\paragraph{Order.} The code of the first stage says which windows occurred and when, but a downstream
neuron that integrates over its own window is again insensitive to the order of events inside it. Reading
the order of items spread over 100~ms with delay lines would need delays spread over tens of milliseconds
within a local circuit, which is not plausible. Two routes avoid this. First, neurons whose windows
straddle the boundary between two items respond only after a particular predecessor; in our earlier
stream simulations such transition detectors appeared for frequent predecessors. At each stage, windows
that straddle the boundaries of the stage below carry local order, and longer windows carry it over
longer spans. Second, oscillations can compress sequences: theta phase precession replays sequences of
place fields within one theta cycle at up to tenfold compression, bringing behavioural sequences into the
range of STDP \citep{Skaggs1996}. Recurrent connections are a third possibility. We leave these to later
work.

\paragraph{Limitations.} One pattern at a time; fixed, uniform delays; no recurrent connections; one
neuron type; lateral inhibition that is instantaneous and global, with two decay times. The sweep of the
shared fraction and the delay range and the factorial comparison with inhibition used 300~s of training and
five patterns (Methods). The pattern-profile correlation is measured, not derived; a closed form for it would say
why delays decorrelate the pattern-driven input more than the background. Jitter tolerance was measured at 1~ms only and for the uncoupled populations
only. Streams of several patterns are left for later work; for equally frequent patterns a single neuron
of this kind keeps at most $D_{\mathrm{ret}}=(W(\tstar)-c)/(|\wout|-c)$ of them, about two at
$\wout=-A_+/10$, where $c$ is the depression a winner receives at spikes on other patterns
\citep{Paper1}, so a population of $N$ neurons holds at most about $N D_{\mathrm{ret}}$ positions across
patterns. The window control and the training to 3600~s used 100 neurons per pattern.

\section{Methods}

\paragraph{Neuron and plasticity.} As in \citet{Paper1}. Leaky integrate-and-fire neuron with delta
synapses, $\theta=1$, reset to 0, refractory period 2~ms, $\tau_m\sim U(10,20)$~ms, weights in
$[0,\wmax]$ with $\wmax=0.1$. Additive nearest-spike STDP: at each output spike every synapse changes by
$W(\Delta t)+\wout$, where $\Delta t$ is the time since its last arrival and
$W(\Delta t)=A_+[(1+a)e^{-\Delta t/\tau_+}-a\,e^{-\Delta t/\tau_d}]$ with $\tau_+=8$~ms, $\tau_d=20$~ms and
$a$ set so that $W$ crosses zero at 8~ms. $A_+=\wmax/60$, $\wout=-A_+/10$. No post-before-pre term in the
main results; Supplementary Information S1 adds the short potentiating lobe of \citet{Paper1}. Initial
weights are uniform in $[0,\wmax]$, drawn independently for each neuron.

\paragraph{Background.} Each neuron receives private excitatory and inhibitory Poisson inputs at 1~kHz each,
with equal weights $\sigma/\sqrt{\nu\tau_m}$ and $\sigma=0.05\theta$, so the background has zero mean.

\paragraph{Input.} Afferents fire Poisson spikes at 2~Hz. A frozen pattern of 100~ms is drawn with 232
spikes on 1000 afferents, or 464 spikes on 2000 afferents, at uniform times on random afferents. It is
pasted at random onsets with a duty cycle of 0.25 and a minimum gap of 100~ms; background spikes inside a
presentation are removed. Training lasts 900~s; tests use 200~s of a new stream, frozen weights, and a
second test stream with Gaussian jitter of SD 1~ms on every pattern spike.

\paragraph{Connectivity and delays.} With full connectivity each neuron reads all 1000 afferents. With half
connectivity the input has 2000 afferents and each neuron reads a random 1000 of them, so two neurons share
on average half of their afferents. Delays are drawn independently for each contact from $U(0,10)$~ms or
set to zero. Each neuron has its own seed for weights, delays, $\tau_m$ and background.

\paragraph{Lateral inhibition.} All neurons of a population read the same 1000 afferents without delays
and are simulated together on the shared input. At each output spike, every other neuron receives an
instantaneous change of $-J$ in its membrane potential, which then decays with its own membrane, or is
reset if the neuron is refractory. Each neuron's private background is processed exactly between two input
spikes. A kick from a spike that falls between two input spikes is applied exactly to neurons not yet
advanced past it and with its decay to the others, so only background-driven spikes within one interval
between input spikes, about 0.5~ms, can escape an inhibition they should have felt. Neurons that cross
threshold on the same input spike are taken in a random order, and the kick of the first applies to the
others at once. Tests are run with the inhibition on. For the removal test, half of the neurons are removed
at random after learning and the rest are tested again, with the inhibition among them.

\paragraph{Factorial comparison.} For Table~\ref{tab:factorial} a second simulator puts every event of a
population, the arrival of an input spike at one contact of one neuron and every kick of each neuron's
private background, into one queue ordered in time, so that all neurons are advanced in strict time order
and every inhibitory kick reaches every neuron at its true time. Inhibition is a separate variable $h$ that
jumps by $J$ at every spike of another neuron and decays with a time constant $\tau_I$, either the receiving
neuron's $\tau_m$ or 2~ms; the neuron fires when $V-h$ reaches threshold, and both are reset at a spike and
held at zero during the refractory period. With $\tau_I=\tau_m$ this is the model above. With $\tau_I<\tau_m$
the potential $V-h$ can rise between events as $h$ decays; such crossings are found analytically and
processed in time order. Neurons that receive the same input spike at the same time are taken in a random
order. We checked the simulator against a fine-step integration with a step of $10^{-4}$~ms, with delays,
sparse contacts and $\tau_I=2$~ms, where all output spikes agreed within 0.01~ms, and against the simulator
above with $\tau_I=\tau_m$ and frozen weights, where in 100 runs of 1.5~s the output spikes were identical up
to the first difference, which was always two neurons crossing threshold on the same input spike and taken
in another random order. Populations of 100 neurons were trained for 300~s on five patterns and tested on
100~s with the inhibition on.

\paragraph{Training time of the factorial and the sweep.} Both used 300~s of training instead of 900~s.
Where the conditions coincide with the main runs, the results agree within the spread over patterns: half
of the afferents with delays gives $29.7\pm3.4$ effective positions at 100 neurons, against $29\pm4$ after
900~s, and $36.8\pm5.0$ at 200 neurons, against $38.2\pm6.4$; all afferents with delays gives 27.2 against
26.5, and half of the afferents without delays 23.7 against 20.9; and inhibition at $J=0.25\theta$
decaying with the membrane locks 13\% of the neurons, against 12.4\%. The exception is all afferents
without delays, where the slow creep merges groups of copies: 7.8 effective positions at 200 neurons
after 300~s against 4.9 after 900~s, consistent with the further fall to 3.8 at 3600~s
(Table~\ref{tab:window}). Training longer would therefore lower the numbers for this condition and
strengthen the comparisons in which it is the reference.

\paragraph{Correlation sweep.} For Fig.~\ref{fig:sweep} each neuron reads 1000 contacts drawn from $1000/f$
afferents, with patterns of $232/f$ spikes per 100~ms so that the pattern drive per neuron is the same in
every condition, and delays $U(0,D)$. 200 uncoupled neurons per pattern were trained for 300~s on five
patterns and tested on 100~s; the two correlations were measured before learning on 40 of them, as above.

\paragraph{Input correlation.} For Eq.~\eqref{eq:corr}, a spike of a shared afferent at time $s$ contributes
$w_{1j}e^{-(t-s-d_1)/\tau_1}$ and $w_{2j}e^{-(t-s-d_2)/\tau_2}$. With $d_2-d_1=\Delta\ge0$, the integral of the
product of the two kernels is $e^{-\Delta/\tau_1}\tau_1\tau_2/(\tau_1+\tau_2)$, and each variance is
$\tau_i/2$. Averaging over independent weights gives Eq.~\eqref{eq:corr}; $\langle g\rangle$ is averaged by
Monte Carlo over $\tau_m$ and delays. The fluctuation correlation was measured on 20~s of pure Poisson
background, with the drive of each neuron filtered by its own membrane on a 0.25~ms grid, as the mean
pairwise Pearson correlation over 40 neurons. The pattern-profile correlation uses the drive of the pattern
alone, from which each neuron's expected drive under a pattern of the same rate is subtracted to remove the
common rise at onset, correlated over pattern time from 20~ms to the end of the pattern.

\paragraph{Window control and stability.} The first 100 neurons of each pattern, with the seeds, patterns
and streams of the main runs, were trained for 900~s with the three-phase window or with the plain window
$W(\Delta t)=A_+e^{-\Delta t/\tau_+}$, $\tau_+=8$~ms, all else unchanged, and tested on 200~s of a new
stream. For the stability run the three-phase neurons were trained on one stream of 3600~s and tested at
900, 1800 and 3600~s with frozen weights.

\paragraph{Measures.} A neuron is locked if it responds to at least 70\% of test presentations with at most
3~Hz of false alarms. Reproducible output times are the times at which a spike falls within $\pm1$~ms on at
least 70\% of presentations; each is set to the median of the actual output times within that tolerance.
Positions are the first reproducible times of all locked neurons, merged greedily within 1~ms. If a
fraction $p_i$ of the locked neurons sits at position $i$, the effective number of positions is
$1/\sum_i p_i^2$. The driving spikes of an output spike at time $t_o$ are found by taking the pattern spikes
that arrive before $t_o$ from the most recent backwards, each weighted by its current weight and its decay to
$t_o$, until their sum reaches threshold, or 90\% of the whole pattern-driven potential when the pattern alone
stays below threshold. The integration window is $t_o$ minus the earliest arrival among them; the receptive
field is the span of their pattern times. Two neurons at one position are copies if the Jaccard overlap of
their driving spikes is at least 0.5. Coverage is the fraction of a 0.25~ms grid on the pattern inside at
least one receptive field; the longest hole is the longest run of uncovered grid points. Curves against
population size use 20 random subsets per size.

{\sloppy \paragraph{Code.} Event-driven exact simulation in Python with Numba. Scripts:
\texttt{experiments/pop\_decorrelation.py} (uncoupled runs), \texttt{experiments/pop\_inhibition.py}
(inhibited runs), \texttt{experiments/pop\_window\_time.py} (window control and stability),
\texttt{experiments/pop\_coupled.py} and \texttt{experiments/pop\_factorial.py} (factorial comparison),
\texttt{tests/test\_pop\_coupled.py} (checks of the simulator), \texttt{experiments/pop\_sweep.py}
(correlation sweep), \texttt{experiments/fig\_pop\_schematic.py} (Fig.~\ref{fig:scheme}), \texttt{experiments/pop\_examples.py}, \texttt{experiments/pop\_stats\_fig.py},
\texttt{experiments/pop\_theory\_fig.py} and \texttt{experiments/pop\_inh\_fig.py} (figures), built on
\texttt{stdp\_core.py} of \citet{Paper1}. The code is provided as Supplementary Code with this preprint.\par}

\paragraph{Competing interests.} The authors declare no competing interests.

\section*{Supplementary Information}
\paragraph{S1. The short potentiating lobe.} Adding the post-before-pre potentiating lobe of \citet{Paper1}, with amplitude $A_+/4$ and time constant 1~ms, makes the neurons robust to jitter without changing how the population divides the pattern. With all afferents and no delays, the fraction of neurons locked under 1~ms jitter is $0.91\pm0.05$ against $0.78\pm0.10$ without the lobe, the effective number of positions is $5.7\pm1.6$ against $4.9\pm0.7$, and the coverage $0.60\pm0.04$ against $0.57\pm0.05$. With half afferents and delays, locked under jitter is $0.90\pm0.02$ against $0.81\pm0.03$, effective positions $38.2\pm5.1$ against $38.2\pm6.4$, and coverage $0.96\pm0.03$ against $0.94\pm0.03$. Five patterns, 200 neurons each. The lobe acts on each neuron's margin, not on the division of the pattern.

\FloatBarrier

\end{document}